\documentclass[conference]{IEEEtran}
\IEEEoverridecommandlockouts

\usepackage{cite}
\usepackage[T1]{fontenc}
\usepackage[varqu,varl,scaled=0.95]{zi4} 
\usepackage{amsmath,amssymb,amsfonts}
\usepackage{amsthm}
\usepackage{algorithmic}
\usepackage{amsfonts} 
\usepackage{graphicx}
\usepackage{textcomp}
\usepackage{xcolor}
\usepackage{listings}
\usepackage{booktabs}
\usepackage{tikz}
\usetikzlibrary{shapes.geometric, arrows.meta, positioning, fit, backgrounds}
\usepackage{hyperref}
\usepackage{cleveref}

\AtBeginDocument{\mathchardef\mathcomma=\mathcode`\,\mathcode`\,="8000\relax}
{\catcode`,=\active\gdef,{\mathcomma\penalty\relpenalty}}

\newtheorem{definition}{Definition}
\Crefname{definition}{Definition}{Definitions}
\newtheorem{proposition}{Proposition}
\Crefname{proposition}{Proposition}{Propositions}

\lstdefinelanguage{SeQL}{
  sensitive=true,
  morestring=[b]",
  morecomment=[l]{\#},
}
\def\BibTeX{{\rm B\kern-.05em{\sc i\kern-.025em b}\kern-.08em
    T\kern-.1667em\lower.7ex\hbox{E}\kern-.125emX}}
\begin{document}

\title{\textbf{SeQL}: An Expressive Query Language\\for Patterns over Sequence Inverted Indexes}

\author{\IEEEauthorblockN{Christos Balaktsis}
\IEEEauthorblockA{Aristotle University\\
Thessaloniki, Greece \\
balaktsis@csd.auth.gr}
\and
\IEEEauthorblockN{Neron M. Panagiotopoulos}
\IEEEauthorblockA{Aristotle University\\
Thessaloniki, Greece \\
npanagii@csd.auth.gr}
\and
\IEEEauthorblockN{Anastasios Gounaris}
\IEEEauthorblockA{Aristotle University\\
Thessaloniki, Greece \\
gounaria@csd.auth.gr}
}

\maketitle

\begin{abstract}
Analysing large logs of events grouped into traces, such as process cases, user sessions, or security incidents, often requires retrieving the traces that contain a behavioural pattern.
Index-based detectors answer such queries efficiently by pruning traces through an activity inverted-index before validating the rest, but accept only restricted patterns, whereas expressive SQL variants such as \texttt{MATCH\_RECOGNIZE} or Complex Event Processing (CEP) languages scan the whole log for every query.  To that end, we present the \emph{Sequence Query Language} (SeQL), a compact, regex-like language designed as the front-end of index-based detectors.  SeQL supports alternation, Kleene and optional quantifiers, attribute conditions against literals or cross-activity variables with arithmetic offsets, and a position-scoped negation.  A pattern compiles into the ordered activity pairs whose order it fixes, each annotated with data conditions and with the activities forbidden in between: the pairs that every match contains prune the traces, auxiliary pairs retrieve the other events that validation needs, and a CEP engine validates the reduced traces.  We formalise the grammar, the match semantics, and the compilation, show that index-based pruning and retrieval preserve the answer of every query, implement SeQL as the pattern language of a known pattern query processor that uses OpenCEP validation, and relate it to existing query languages.
\end{abstract}


\section{Introduction}
\label{sec:intro}

Analysing large logs of events grouped into traces\footnote{Following~\cite{mavroudopoulos2025sequential}, we use \emph{trace} for any logically related group of events, which various domains call a case or a session, and \emph{activity} for an event type.}, such as process cases~\cite{vanderaalst2016pm}, user sessions~\cite{srivastava2000webusage}, or security incidents~\cite{navarro2018multistep}, often requires retrieving the traces that contain an occurrence of a behavioural pattern: a \emph{chain} of activities, possibly with alternative or repeated steps, with activities that must not occur in between, and with conditions on the data attributes of the events.  In process mining~\cite{vanderaalst2016pm}, a healthcare analyst might ask, for example: ``Find all cases in which \texttt{Triage} is followed by a \texttt{Lab\_Order} performed by the same nurse and then by a \texttt{Discharge}, with no \texttt{Readmission} in between.''

In business processes, such queries underlie conformance checking~\cite{carmona2018conformance}, compliance checks on data and resources such as the four-eyes principle~\cite{ramezani2014compliance}, the analysis of deviant cases~\cite{nguyen2014deviance}, and the selection of sub-logs for further analysis~\cite{berti2023pm4py, navarro2018multistep}. These queries are \emph{ad hoc}: the pattern of interest is not known in advance, need not be frequent, and an analyst typically refines it over several queries~\cite{mavroudopoulos2025sequential}. Since logs grow continuously, interactive use requires response times that do not grow with the size of the whole log.

Complex Event Processing (CEP) engines~\cite{agrawal2008saseplus,giatrakos2020cer} and SQL's \texttt{MATCH\_RECOGNIZE}~\cite{michels2018sql2016} can evaluate such patterns by treating the log as a stream, but they keep no index and therefore read the entire log for every query, which does not scale to large logs~\cite{mavroudopoulos2021sequence}.  \emph{Index-based} pattern detectors~\cite{nanopoulos2002indexing,mavroudopoulos2026comprehensive} instead build inverted indices once, at ingestion time, and answer each query by \emph{filter-and-verify}: they look up the index keys derived from the pattern, discard the traces that lack a key that every match requires, and validate only the surviving traces, reduced to the retrieved events.  The keys are single activities or, as in SIESTA~\cite{mavroudopoulos2026comprehensive}, ordered activity pairs; a pair entry already witnesses that $A$ precedes $B$ in a trace, so pair keys prune on order as well as on presence.  With this design, SIESTA answers ten-activity patterns with negation and repetition within seconds, whereas the ELK stack times out after ten minutes, and it outperforms CEP and SQL~\cite{mavroudopoulos2026comprehensive}.

Both the efficiency and the correctness of filter-and-verify rest on how a pattern is translated into index keys.  A key may serve as a pruning condition only if every match of the pattern contains it.  Conversely, every event that validation needs must be retrieved; otherwise, the reduced trace may lose a match or admit one that the full trace refutes. For a plain sequence $\langle A, B, C\rangle$, the consecutive pairs $(A,B)$ and $(B,C)$ suffice.  Once a pattern contains alternation, Kleene and optional operators, exclusions, and cross-activity data conditions, the required keys differ per alternative, a starred or optional activity may be absent, a negated activity must be handled, and data conditions are invisible to the index.

Existing work offers either the expressiveness or the index, but not both.  Expressive pattern languages, such as \texttt{MATCH\_RECOGNIZE}, CEP languages~\cite{agrawal2008saseplus,esper}, Celonis PQL~\cite{vogelgesang2022celonis}, and SAP SIGNAL~\cite{kampik2023signal}, are evaluated over the stored events and do not define how a pattern maps to the keys of an index. Declarative specifications such as MP-Declare~\cite{burattin2016mpdeclare,schonig2016mpdeclare2} additionally state each binary relationship as a predefined template. Index-based detectors expose restricted query interfaces: SIESTA accepts a positional list of activities, each with at most one operator, admits alternatives only at single positions, and supports no conditions on data attributes~\cite{mavroudopoulos2026comprehensive}.

To that end, we introduce \textbf{SeQL} (Sequence Query Language), a compact, regex-like pattern language designed as the front-end of index-based pattern detectors. The compiler extracts the information needed for filter-and-verify processing. For each alternative, it identifies the activity pairs whose order is fixed by the pattern and derives the \emph{required} pruning keys from them. Each pair is annotated with its endpoints' data conditions and a \emph{forbidden-between} set derived from the negation operators. The compiler also extracts \emph{auxiliary} pairs to retrieve the remaining events needed for validation. A CEP engine then validates the pattern on the reduced traces. The compiler targets activity-pair indices such as SIESTA's, but only the final key-extraction step is specific to pairs. For a single-activity index, key extraction simply yields the pattern's positive activity labels as the required keys.

Concretely, we make the following threefold \emph{contribution}:
\begin{enumerate}
  \item[i.] The \textbf{SeQL grammar}, with alternation, quantifiers, negation, and data-attribute annotations that bind named variables across activities with offsets (\Cref{sec:language}).
  \item[ii.] A \textbf{formal compilation} of SeQL patterns into the required and auxiliary keys of an activity-pair index, including a \emph{position-scoped} negation whose forbidden-between semantics is local to each pair, together with a formal match semantics under which pruning discards no matching trace and validation on the reduced traces preserves the answer (\Cref{sec:semantics,sec:correctness}).
  \item[iii.] An \textbf{implementation} as the pattern language of the SIESTA query processor, with index-based retrieval and pruning, and CEP validation through OpenCEP~\cite{opencep}, illustrated on a running example (\Cref{sec:index,sec:example,sec:prototype}).
\end{enumerate}
\noindent
Additionally, we discuss how SeQL \emph{relates} to index-based detectors, pattern languages, along with its limitations left as future work directions (\Cref{sec:related,sec:limits,sec:conclusion}).

\section{Background and Related Work}
\label{sec:related}

Mavroudopoulos et al.~\cite{mavroudopoulos2025sequential} propose a unified notation and terminology for pattern detection across CEP, sequential pattern mining, string matching, and process mining, against which SeQL's operators can be positioned.  CEP systems such as Esper~\cite{esper} and SASE+~\cite{agrawal2008saseplus} evaluate event patterns with rich attribute semantics and negation~\cite{giatrakos2020cer}, and the cost of expensive operators such as Kleene closure has been studied in~\cite{zhang2014expensive}.  DejaVu~\cite{dindar2009dejavu} evaluates such patterns over archived as well as live event streams within a relational engine.  SQL's \texttt{MATCH\_RECOGNIZE} clause~\cite{michels2018sql2016} brings regular-expression patterns to stored tables, and Celonis PQL~\cite{vogelgesang2022celonis} and SAP SIGNAL~\cite{kampik2023signal} offer regex-like pattern matching over event data.  These languages evaluate a pattern over the events themselves: they neither expose an intermediate pair structure nor define how a pattern maps to the keys of an inverted index, so on a stored log a query reads the data instead of pruning it through an index~\cite{mavroudopoulos2021sequence}.  SeQL reuses their operators but is compiled for an index, and it delegates validation to a CEP engine only after index-based pruning.

\emph{Filter-and-verify} over a prebuilt index is established for regular expressions over text: FREE~\cite{cho2002free} uses an index to identify the text units that may contain a match and runs the matcher only on these.  SeQL applies the same scheme to traces of events, where pair keys also constrain order, and where negation and data conditions make the retrieval of the events that validation needs a problem of its own.  Over event logs, signature-based indexing of access logs~\cite{nanopoulos2002indexing} and set-containment joins~\cite{deng2019lcjoin} answer pattern queries through an index.
SIESTA~\cite{mavroudopoulos2026comprehensive} indexes ordered activity pairs, originally proposed for sequence detection in event logs~\cite{mavroudopoulos2021sequence}, together with single activities and per-pair statistics.  Its query interface, however, is a positional list of activities with one operator each, alternatives are allowed only at single positions, and conditions on data attributes are not supported.  SeQL generalises its key derivation to arbitrary nesting of alternation, quantifiers, negations, supporting data conditions. In \Cref{sec:prototype}, it is presented as a compatible DSL for its query processor. 

Elasticsearch (ELK~\cite{elasticeql}) stack answers similar sequence queries backed by a single term-based inverted index. Its Event Query Language (EQL) supports time-bounded sequences, expiration events, bounded repetition, and missing events, and relates events through equality join keys; it does not, however, detect every match, and it fails on most complex patterns over large logs in~\cite{mavroudopoulos2026comprehensive}. SeQL could be trivially adopted by ELK by modifying the compilation procedure to emit single activities.

Inspired by classical pattern detection, \emph{process querying}~\cite{polyvyanyy2017querying} studies methods that filter and manipulate repositories not of events, but process models.  PQL~\cite{polyvyanyy2024pql} queries collections of process models through behavioural relations between their tasks, rather than event logs.  Other languages move beyond the single-case event log: DAPOQ-Lang~\cite{demurillas2022dapoq} queries event data together with its data perspective, Esser and Fahland~\cite{esser2021graph} store multi-dimensional event data as labelled property graphs that are queried in Cypher, and OCPQ~\cite{kuesters2025ocpq} supports querying and constraint checking over object-centric event data.  SeQL, in contrast, targets case-centric indexed traces.

The expressivity required to describe behaviours in logs has been also assessed in terms of \emph{process representation}. Declare~\cite{pesic2007declare} specifies a process as a set of binary templates over activity labels, expressed in Linear Temporal Logic (LTL)~\cite{pnueli1977ltl,degiacomo2013ltlf}, and MP-Declare~\cite{burattin2016mpdeclare} adds the data perspective through activation, correlation, and target conditions.  A correlation condition can require, for instance, that the \texttt{resource} attribute of event $A$ equal that of event $B$, as SeQL's \texttt{A[resource=\$1] B[resource=\$1]} does; MP-Declare, however, states each binary relationship as a separate, predefined template instance, whereas a SeQL pattern describes a whole, arbitrary chain of them. The LTL Checker~\cite{vanderaalst2005ltlchecker} and the LTL-based filters of PM4Py~\cite{berti2023pm4py} select the traces that satisfy a fixed formula or template, and Chesani et al.~\cite{chesani2009compliance} classify traces as compliant with ConDec-inspired rules by mapping them to logic programs.  All of these evaluate the property trace by trace on the log, whereas SeQL composes such conditions into a single pattern that is answered through an index.

In summary, expressive pattern languages define no mapping from a pattern to the keys of an index, whereas index-based detectors expose restricted query interfaces.  SeQL fills this gap with a regex-like language, whose patterns compile into the required and auxiliary keys of an index.

\section{The Sequence Query Language}
\label{sec:language}
In this section, we present the formal specifications of SeQL along with a set of examples for the convenience of the reader.

\subsection{Syntax and Specifications}
\label{sec:syntax}

A SeQL \emph{pattern} is a string over an alphabet of activity names (arbitrary identifiers).  Activity names may carry attribute annotation blocks and are combined with the operators of the grammar in \Cref{lst:grammar}.

\begin{figure}[t]
\begin{lstlisting}[language={}, caption={SeQL grammar (EBNF).}, label=lst:grammar]
pattern    ::= or_expr
or_expr    ::= seq_expr ('||' seq_expr)*
seq_expr   ::= element+
element    ::= neg_atom quantifier?
neg_atom   ::= '!' atom | atom
quantifier ::= '*' | '+' | '?'
atom       ::= activity | '(' or_expr ')'
activity   ::= (LABEL | STRING) ('[' attr_list ']')?
attr_list  ::= attr (',' attr)*
attr       ::= LABEL cmp_op attr_value
cmp_op     ::= '=' | '!=' | '<' | '<=' | '>' | '>='
attr_value ::= STRING | var_expr
var_expr   ::= VAR (('+' | '-') INT)?
LABEL      ::= [A-Za-z_][A-Za-z0-9_:\]*
STRING     ::= '"' ([^"\] | '\' ANY)* '"'
VAR        ::= '$' [0-9]+
INT        ::= [0-9]+
\end{lstlisting}
\end{figure}

\noindent The main lexical and syntactic rules are as follows.
\begin{itemize}
  \item \textbf{Activity names.} Activity names are strings separated by whitespace, brackets or operators; whitespace is otherwise insignificant. A \emph{single} activity identifier is encapsulated in optional quotation marks, such as \texttt{"Submit Application"}, which may be ommited when no whitespace is used, as in \texttt{Submit\_Application}. Identifiers may also contain reserved characters, \texttt{:} and \texttt{\textbackslash}, which accommodates lifecycle-qualified names such as \texttt{Review:complete} by using \texttt{\textbackslash} as a text escape.
  \item \textbf{Sequence and alternation.}  A sequence is a left-to-right concatenation of elements.  Alternation (\texttt{||}) separates alternative sequences and binds more loosely than concatenation, which in turn binds more loosely than the postfix quantifiers.  Quantifiers follow the standard conventions of regular expressions.
  \item \textbf{Negation.}  The prefix \texttt{!} marks an activity or a parenthesised group as \emph{forbidden between} the surrounding positive activities. An exclusion applies only to the gap in which it is written: in \texttt{A !X C D}, an $X$ between $C$ and $D$ is allowed.  A pattern must contain at least one positive activity, so \texttt{!A} alone is invalid.
  \item \textbf{Attribute annotations.}  Annotations appear in square brackets.  Each one compares an attribute value, using one of \texttt{=}, \texttt{!=}, \texttt{<}, \texttt{<=}, \texttt{>}, \texttt{>=}, with either a literal string or a variable \texttt{\$k, $k \in \mathbb{N}$}, optionally shifted by an arithmetic offset. Literal values are always quoted, including numeric ones, e.g., \texttt{amount=100}.
\end{itemize}

\noindent\Cref{tab:examples} lists representative SeQL patterns with interpretation.

\begin{table*}[t]
\caption{SeQL pattern examples.}
\label{tab:examples}
\centering
\small
\begin{tabular}{@{}p{6.4cm}p{9.6cm}@{}}
\toprule
\textbf{Pattern} & \textbf{Interpretation} \\
\midrule
\texttt{A B*(C||D)}
  & $A$ is followed by zero or more $B$s and then by either $C$ or $D$. \\
\texttt{A[resource="nick"] B* C}
  & As above, but $A$ must have \texttt{resource}=\texttt{"nick"}. \\
\texttt{A[res=\$1] B[res=\$1]* C}
  & $A$ and every $B$ share the same \texttt{res} value (bound to \texttt{\$1}). \\
\texttt{A[amount=\$1] B[amount=\$1+5]* (C||D)}
  & The \texttt{amount} of $B$ is exactly 5 more than that of $A$. \\
\texttt{A[res!="bot"] B}
  & $A$, not performed by \texttt{"bot"}, precedes $B$. \\
\texttt{A[amount>=1000] B}
  & $A$ has an \texttt{amount} of at least 1000. \\
\texttt{A[res=\$1] B[res!=\$1]}
  & $B$ is performed by a different \texttt{res} than $A$. \\
\texttt{A[requested=\$1] B[granted<=\$1]}
  & The \texttt{granted} value of $B$ does not exceed the \texttt{requested} value of $A$. \\
\texttt{"Submit Application" Review:complete}
  & A quoted label followed by a colon-qualified label. \\
\texttt{A !X C}
  & $A$ precedes $C$, and no $X$ occurs in between. \\
\texttt{A !(X||Y) C}
  & $A$ precedes $C$, and neither $X$ nor $Y$ occurs in between. \\
\bottomrule
\end{tabular}
\end{table*}

\subsection{Attribute Annotations}
\label{sec:attrs}

An attribute annotation \texttt{name\,op\,value} inside \texttt{[\ldots]}, with $\mathit{op} \in \{\texttt{=}, \texttt{!=}, \texttt{<}, \texttt{<=}, \texttt{>}, \texttt{>=}\}$, constrains the named attribute of the event that matches the annotated activity occurrence. By comma-separation, multiple attribute annotations can be placed on the activity, which must all hold. Attribute annotations support \emph{literal values}, as well as \emph{variables}.

\smallskip\noindent\textbf{Literal values.}
\texttt{A[resource="nick"]} requires the \texttt{resource} attribute of every matching $A$-activity to equal the string \texttt{"nick"}; \texttt{A[resource!="nick"]} requires it to differ from \texttt{"nick"}; and \texttt{A[amount>=1000]} requires the \texttt{amount} to be at least 1000.

\smallskip\noindent\textbf{Variables.}
A variable \texttt{\$k}, with $k \in \mathbb{N}$ assigns a \emph{name} to an attribute value; the number $k$ is an arbitrary identifier and does not refer to any position in the pattern.

\begin{itemize}
  \item \emph{Binding.}  Within an OR-branch, the first occurrence of \texttt{\$k} on a positive activity, in written order, must be a plain binding \texttt{name=\$k}, which binds \texttt{\$k} to the value of attribute \texttt{name} of the matched event.
  \item \emph{Use.}  Every later occurrence \texttt{name$'$\,op\,\$k} compares attribute \texttt{name$'$} of its own event with the bound value.  The two attribute names may differ: \texttt{A[x=\$1] B[y=\$1]} requires $B.y = A.x$, and \texttt{A[x=\$1] B[y>=\$1]} requires $B.y \geq A.x$.
  \item \emph{Offsets.}  An arithmetic offset shifts the bound value: \texttt{A[amount=\$1] B[amount=\$1+5]} requires the \texttt{amount} of $B$ to equal that of $A$ plus five, and \texttt{\$1-5} subtracts instead.
  \item \emph{Validity.}  The parser rejects a pattern that compares a variable before binding it, such as \texttt{A[x>\$1] B[y=\$1]}.
\end{itemize}
Each OR-branch binds its variables independently: in \texttt{(A[r=\$1] || B[s=\$1]) C[t=\$1]}, \texttt{\$1} takes its value from $A$ or from $B$, depending on which alternative the match takes. A pattern may use several variables, e.g., \texttt{A[x=\$1, y=\$2] B[x=\$2, y=\$1]}, and one variable may relate several activities to a single anchor: For instance \texttt{A[res=\$1] B[res=\$1] C[res!=\$1]} expresses the four-eyes principle.

\smallskip\noindent\textbf{Comparison semantics.}
The parser records operators and offsets without checking whether the attribute's type supports them.  The CEP engine applies the following rules:
\begin{itemize}
  \item \emph{Equality} holds if the two values are identical, or if both are numeric and numerically equal (so \texttt{"10"} $=$ \texttt{"10.0"}).
  \item \emph{Ordering} is numeric when both values are numeric and lexicographic otherwise; lexicographic order sorts ISO-8601 timestamps chronologically.
  \item An \emph{offset} requires both values to be numeric.
  \item A \emph{missing attribute} never satisfies a constraint, including not satisfying the \texttt{!=} operator.
\end{itemize}

\section{Pattern Parsing}
\label{sec:semantics}
We now describe how a SeQL pattern is expanded into flat branches, and then define when a trace satisfies a match.

\subsection{Linearisation and OR Resolution}
\label{sec:linearise}
\label{sec:negation}

\emph{Linearisation} $\mathcal{L}(p)$ expands a pattern $p$ into a finite set of sequences, resolving alternation outside negation into separate branches. Each sequence contains positive activities to be matched and \emph{forbidden markers} to be checked in the corresponding gaps. Let $\mathcal{A}$ be the set of attribute-annotated activities. A \emph{bound activity} is a triple $(a,q,\mathit{neg}) \in \mathcal{A} \times \{1,?,+,*\} \times \{\mathsf{true},\mathsf{false}\}$, where $q$ is the effective quantifier and $\mathit{neg}$ distinguishes forbidden markers from positive activities.

\smallskip\noindent\textbf{Negated groups.}
An alternation inside negation contributes all its activities as forbidden markers to the same branch. Thus, \texttt{!(X||Y)} forbids both $X$ and $Y$, rather than choosing which one to forbid. The helper function $F$ collects these activities. irrespective
of their order or quantifiers:
\begin{align*}
F(a)                        &= \{a\} \\
F(p_1\,||\,p_2)             &= F(p_1) \cup F(p_2) \\
F(e_1\,e_2\cdots e_n)       &= \textstyle\bigcup_i F(e_i) \\
F(e^{\mathbf{q}})           &= F(e)
\end{align*}
\noindent 
For example, $F(X\,Y^*)=\{X,Y\}$, so \texttt{!(X Y*)} excludes every occurrence of either activity in the corresponding gap.

\smallskip\noindent\textbf{Quantifier propagation.}
A group's quantifier is pushed down to each activity and composed with its own quantifier by $\mathsf{merge}$: $\mathsf{merge}(q,1)=\mathsf{merge}(1,q)=q$ and $\mathsf{merge}(q,q)=q$; all remaining combinations yield $*$. For example, \texttt{A (B C+)?} linearises to \texttt{A B? C*}. These rules define the quantifiers of individual bound activities; they do not preserve repetition of a multi-activity group as a unit (\Cref{sec:match}).

\begin{definition}[Linearisation]\label{def:lin}
The function $\mathcal{L}$ maps a pattern node to a set of sequences of bound activities:
\begin{align*}
\mathcal{L}(a)     &= \{[\,(a,1,\mathsf{false})\,]\}
  \qquad \text{for activity } a \in \mathcal{A},\\
\mathcal{L}(\texttt{!}\,p) &= \{[\,(a,1,\mathsf{true}) \mid a \in F(p)]\},\\
\mathcal{L}(p_1\,||\,p_2) &= \mathcal{L}(p_1) \cup \mathcal{L}(p_2),\\
\mathcal{L}(e_1\,e_2\cdots e_n) &=
  \mathcal{L}(e_1) \times \mathcal{L}(e_2) \times \cdots \times \mathcal{L}(e_n),\\
\mathcal{L}(e^{\mathbf{q}}) &=
  \bigl\{[\,(a, \mathsf{merge}(q_a, \mathbf{q}), \mathit{neg}) \\
  &\qquad\quad \mid (a,q_a,\mathit{neg}) \in s] \mid s \in \mathcal{L}(e)\bigr\}.
\end{align*}
Here, $\times$ denotes the Cartesian product followed by sequence concatenation.
\end{definition}

For example, \texttt{A (B||C) !(X||Y) D} yields two sequences, written as \texttt{A B !X !Y D} and \texttt{A C !X !Y D}. The positive alternation creates two \emph{flat} branches, while the negated alternation contributes both forbidden markers to each.

\subsection{Match Semantics}
\label{sec:match}

A match selects events for the positive activities of one flat branch; forbidden markers constrain the gaps between them.

\begin{definition}[Match]\label{def:match}
Let $t=\langle e_1,\ldots,e_n\rangle$ be a trace with event labels $\lambda(e_j)$ and attribute values $e_j.x$. For some pattern $p$, let
\[
 s=[(a_i,q_i,\mathit{neg}_i)]_{i=0}^{m-1}\in\mathcal{L}(p)
\]
be a linearised sequence of length $m$.
Write $P=\{i\mid\mathit{neg}_i=\mathsf{false}\}$ for its positive positions.A \emph{match} is a choice of sets $M_i\subseteq\{1,\ldots,n\}$, one for each $i\in P$, satisfying M1--M6 (below). Each $M_i$ contains only the event positions selected for that pattern position. Let $S=\{i\in P\mid M_i\neq\emptyset\}$ and $M=\bigcup_{i\in S}M_i$. The following must hold:
\begin{itemize}
  \item[\textbf{M1}] \emph{Labels:} $\lambda(e_j)=a_i.\mathit{label}$ for every $i\in P$ and $j\in M_i$.
  \item[\textbf{M2}] \emph{Quantifiers:} $|M_i|=1$ for $q_i=1$, $|M_i|\le1$ for $q_i=?$, $|M_i|\ge1$ for $q_i=+$, and $|M_i|\ge0$ for $q_i=*$; $M\neq\emptyset$.
  \item[\textbf{M3}] \emph{Order:} $\max M_i<\min M_j$ for all $i<j$ in $S$.
  \item[\textbf{M4}] \emph{Gaps:} for each $k$ with $\mathit{neg}_k=\mathsf{true}$, no event labelled $a_k.\mathit{label}$ occurs strictly between $l_k$ and $r_k$. Here, $l_k$ is the last event position selected by the nearest position of $S$ before $k$ ($0$ if none), and $r_k$ is the first event position selected by the nearest position of $S$ after $k$ ($n+1$ if none).
  \item[\textbf{M5}] \emph{Attributes:} every annotation of a positive activity $a_i$ holds for each $e_j$ with $j\in M_i$ (\Cref{sec:attrs}). Variables are resolved in written order over selected positions: the first annotation mentioning \texttt{\$k} must be a plain binding $x=\texttt{\$k}$ at some position $b$, setting $v_k=e_{\min M_b}.x$. Every event in $M_b$ must have $x=v_k$; later references use this fixed value, with any stated arithmetic offset.
  \item[\textbf{M6}] \emph{Window:} the distance between $e_{\min M}$ and $e_{\max M}$ does not exceed the index's lookback window $w$ (\Cref{sec:index-structure}), measured in positions or time, unless $w=\infty$.
\end{itemize}
The pattern $p$ \emph{matches} $t$ if some $s\in\mathcal{L}(p)$ has a match in $t$; $M$ gives its corresponding event positions.
\end{definition}

Unselected events are skipped but remain subject to \textbf{M4}, which checks labels only, without enforcing annotations on forbidden markers (\Cref{sec:prototype}). Quantification follows the regular-expression reading for single activities, as supported by the CEP adapter; group quantifiers use the activity-wise propagation of \Cref{sec:linearise}.

For example, \texttt{A !X B* C} rejects $\langle A,X,C\rangle$ but matches $\langle A,B,X,C\rangle$: without a selected $B$, the forbidden gap extends to $C$; otherwise, it ends at the first selected $B$. Leading and trailing markers similarly check the trace prefix and suffix.

In \texttt{A[x=\$1]* B[y=\$1]}, omitting $A$ makes $B$ the binder; otherwise, all selected $A.x$ values and $B.y$ must agree. Replacing the final annotation by \texttt{y>\$1} requires at least one selected $A$, since a comparison cannot introduce a binding.

\section{Index-in-Mind Compilation}
\label{sec:index}

SeQL targets activity-pair indices such as SIESTA's~\cite{mavroudopoulos2026comprehensive}. SIESTA originally retrieved pairs of consecutive query activities, pruned traces that lacked a required pair, and validated the surviving traces with a CEP engine. We describe the index and derive its query keys from the branches of $\mathcal{L}(p)$.

\subsection{Index Structure}
\label{sec:index-structure}

The \textsc{PairsIndex} is an inverted index keyed by ordered pairs of activity labels $A,B$:
\begin{align*}
  \mathsf{Index}\;(A, B) &  \to
  \bigl[\,(\mathit{tid},\,
  \mathit{attrs}_A,\, \mathit{attrs}_B)\,\bigr]
\end{align*}

Each entry records that label $A$ occurs at position $\mathit{attrs}_A.pos$ of trace $\mathit{tid}$ and label $B$ at a later position $\mathit{attrs}_B.pos$, together with the rest of the attribute dictionaries of both events.
Pairs are extracted for every ordered label combination present in a trace,
including identity pairs $(A, A)$, under SIESTA's \emph{skip-till-next-match}
policy~\cite{mavroudopoulos2026comprehensive,agrawal2008saseplus}. For a label pair $(A, B)$, the occurrences of $A$ in a trace
are scanned from left to right under the following rules:

\begin{itemize}
    \item an occurrence of $A$ opens an entry with the first $B$ that follows it.
    \item an occurrence of $A$ that lies before the target of the last recorded entry is skipped, since it falls inside that entry; the target itself may open the next entry, so the entries of $\mathsf{Index}(A, A)$ chain consecutive occurrences of $A$.
    \item if the first $B$ after an occurrence of $A$ lies farther than a configurable lookback window $w$, measured in positions or in time, no entry is recorded, and that $B$ remains available to the next occurrence of $A$.
\end{itemize}

For example, in the trace $\langle A_1, A_2, B_3, A_4, B_5, B_6 \rangle$, $\mathsf{Index}(A, B)$ receives the entries $(1, 3)$ and $(4, 5)$. $A_2$ is skipped because it lies inside $(1, 3)$, and $B_6$ is the target of no entry. $\mathsf{Index}(A, A)$ receives $(1, 2)$ and $(2, 4)$. 


\subsection{Compiling Patterns into Index Keys}
\label{sec:pairs}
\label{sec:aux}

For each flat branch, the compiler extracts annotated ordered pairs that capture the order imposed by \textbf{M3} and correspond to index's keys. It also derives auxiliary keys to retrieve events that the index may omit when looking up those ordered pairs.

\smallskip\noindent\textbf{Ordered pairs.}
For each flat branch $s\in\mathcal{L}(p)$ and every $i<j$ among its positive positions $P$, the compiler adds one annotated ordered pair
\[
  (a_i,a_j,q_i,q_j,\mathit{fb}_{ij},\mathit{br}(s))
\]
to the multiset $\mathcal{C}(p)$; $a_i,a_j$ carry activity labels and attribute annotations, $q_i,q_j$ are their effective quantifiers, and $\mathit{br}(s)$ identifies the branch.
If no positive position lies between $i$ and $j$, the forbidden-between set $\mathit{fb}_{ij}$ contains the activity nodes at all intervening negated positions. Otherwise, $\mathit{fb}_{ij}=\emptyset$.

Adjacency is evaluated in $P$, which includes optional positions. If both $a_i$ and $a_j$ are selected, \textbf{M4} excludes the labels in $\mathit{fb}_{ij}$ from the gap between the last selected source event and the first selected target event. 
For example, \texttt{A !X C D} yields $(A,C)$, $(A,D)$, and $(C,D)$, with $\{X\}$ attached only to $(A,C)$. In \texttt{A !X B* C}, the positive position \texttt{B*} makes the forbidden set of $(A,C)$ empty. If a match omits $B$, \textbf{M4} still excludes $X$ between the selected $A$ and $C$.

\smallskip\noindent\textbf{Auxiliary pairs.}
Validation may require repeated occurrences, forbidden events, or
alternative endpoints. To retrieve these events, the compiler adds
auxiliary label pairs to $\mathcal{X}(p)$ (\Cref{sec:filter}). These
pairs serve retrieval only. For each branch $s\in\mathcal{L}(p)$
and each position $k$ in $s$, the compiler applies the following rules.
\begin{itemize}
  \item \emph{Identity pairs.}
  Emit $(a_k.\mathit{label},a_k.\mathit{label})$ if $a_k$ carries
  attribute annotations, is negated, or has $q_k\in\{+,*\}$.

  \item \emph{Negation anchors.}
  For a negated position $k$, scan the positive positions to its
  left, starting with the nearest. For each visited position $i$,
  emit $(a_i.\mathit{label},a_k.\mathit{label})$ and
  $(a_i.\mathit{label},a_i.\mathit{label})$. Stop after the first
  mandatory position ($q_i\in\{1,+\}$). If the scan reaches the
  beginning of the branch without finding a mandatory position,
  also scan to the right using the same stopping rule. For each
  visited position $j$ on the right, emit
  $(a_k.\mathit{label},a_j.\mathit{label})$.

  \item \emph{Wildcard pairs.}
  If $k$ is positive and every other positive position in $s$ has
  quantifier $\ast$ or $?$,
  emit $(\_,a_k.\mathit{label})$ and $(a_k.\mathit{label},\_)$,
  where $\_$ matches any label.
\end{itemize}

Scanning past optional positions covers the gaps that arise when
they are omitted. For \texttt{A B* !X C}, the compiler emits
both $(B,X)$ and $(A,X)$, so an $X$ after the selected $A$ can be
detected even when no $B$ is selected. Similarly,
\texttt{!X A* C D} emits $(X,A)$ and $(X,C)$.

Wildcard pairs cover matches that select events for just one
positive position. For \texttt{!A B+}, $\mathcal{C}(p)$ is
empty, and $\mathcal{X}(p)$ contains $(\_,B)$, $(B,\_)$,
$(A,B)$, $(A,A)$, and $(B,B)$. These pairs retrieve the $B$
occurrences and the preceding $A$ events needed to check
the leading negation.

\section{Illustrative Examples}
\label{sec:example}

An interactive demo playground for SeQL is available online at \url{https://siesta-tool.github.io/SeQL-demo/}.

We illustrate SeQL on a hospital admission log. Each event carries a
\texttt{nurse} attribute identifying the responsible clinician.
In the compiled pairs below, $T$, $L$, $M$, $D$, and $R$ abbreviate
\texttt{Triage}, \texttt{Lab\_Order}, \texttt{Medication},
\texttt{Discharge}, and \texttt{Readmission}, respectively.

\noindent \textbf{Query 1: Activity order.}
Find traces in which triage precedes discharge.
\begin{lstlisting}
Triage Discharge
\end{lstlisting}
The single branch contributes one record to $\mathcal{C}(p)$, $(T,D,1,1,\emptyset,0)$. Its required index key is $(T,D)$, and $\mathcal{X}(p)=\emptyset$.

\noindent \textbf{Query 2. Shared nurse.}
Find traces in which triage precedes a lab order signed by the
triage nurse, followed by discharge.
\begin{lstlisting}
Triage[nurse=$1] Lab_Order[nurse=$1] Discharge
\end{lstlisting}
The required keys are $(T,L)$, $(T,D)$, and $(L,D)$.
Each ordered-pair record retains the annotation of any $T$ or $L$
endpoint. At validation, the selected triage event binds
\texttt{\$1}, and the selected lab order must have the same nurse.
The auxiliary keys $(T,T)$ and $(L,L)$ retrieve alternative
occurrences of the annotated activities.

\noindent \textbf{Query 3. Alternation.}
Find traces in which either medication or a lab order occurs
between triage and discharge.
\begin{lstlisting}
Triage (Medication || Lab_Order) Discharge
\end{lstlisting}
Branch~0 requires $(T,M)$, $(M,D)$, and $(T,D)$.
Branch~1 requires $(T,L)$, $(L,D)$, and $(T,D)$.
The label key $(T,D)$ is shared, while its two records in
$\mathcal{C}(p)$ retain their respective branch identifiers.

\noindent \textbf{Query 4. Exclusion within a gap.}
Find a triage and a later discharge with no readmission between them.
\begin{lstlisting}
Triage !Readmission Discharge
\end{lstlisting}
The sole ordered-pair record is $(T,D,1,1,\{R\},0)$.
The auxiliary keys are $(T,R)$, $(R,R)$, and $(T,T)$.
For example, in $\langle T_1,R_2,T_3,D_4\rangle$ with $w=\infty$,
the index entry for $(T,D)$ links positions 1 and 4.
The key $(T,R)$ retrieves the intervening readmission, and $(T,T)$
retrieves the second triage. Validation therefore rejects $(1,4)$
and accepts $(3,4)$.

\noindent \textbf{Query 5. Separation of duties.}
Find a lab order signed by a nurse other than the one who performed
the preceding selected triage.
\begin{lstlisting}
Triage[nurse=$1] Lab_Order[nurse!=$1]
\end{lstlisting}
The required key is $(T,L)$. As in Query~2, the triage event
binds \texttt{\$1}. Here the comparison on the lab order requires
the two selected events to have different nurse values.

\noindent \textbf{Query 6. Combining operators.}
\begin{lstlisting}
Triage[nurse=$1]
  (!Readmission Lab_Order[nurse=$1]+ Discharge
   || Discharge)
\end{lstlisting}
In branch~0, one or more selected lab orders precede discharge.
Each must be signed by the triage nurse, and no readmission may
occur between triage and the first selected lab order. Branch~1
requires only that discharge follow triage. The branches can
therefore match the same trace while selecting different events.

\begin{table}[t]
\centering\footnotesize
\caption{Ordered-pair records in $\mathcal{C}(p)$ for Query~6.
Here $T_v$ and $L_v$ denote the corresponding activities annotated
with \texttt{nurse=\$1}.}
\label{tab:query6}
\begin{tabular}{@{}cccccc@{}}
\toprule
$a_i$ & $a_j$ & $q_i$ & $q_j$ & $\mathit{fb}_{ij}$ & $\mathit{br}(s)$ \\
\midrule
$T_v$ & $L_v$ & $1$ & $+$ & $\{R\}$    & 0 \\
$T_v$ & $D$   & $1$ & $1$ & $\emptyset$ & 0 \\
$L_v$ & $D$   & $+$ & $1$ & $\emptyset$ & 0 \\
$T_v$ & $D$   & $1$ & $1$ & $\emptyset$ & 1 \\
\bottomrule
\end{tabular}
\end{table}

\Cref{tab:query6} shows why the compiler retains endpoint
quantifiers and branch identifiers. The repeated $L_v$ appears
as the target of one pair and the source of another, while
$(T_v,D)$ occurs once in each branch. The auxiliary keys across
both branches are $(T,T)$, $(L,L)$, $(R,R)$, and $(T,R)$.

\section{Query Evaluation in SIESTA}
\label{sec:prototype}

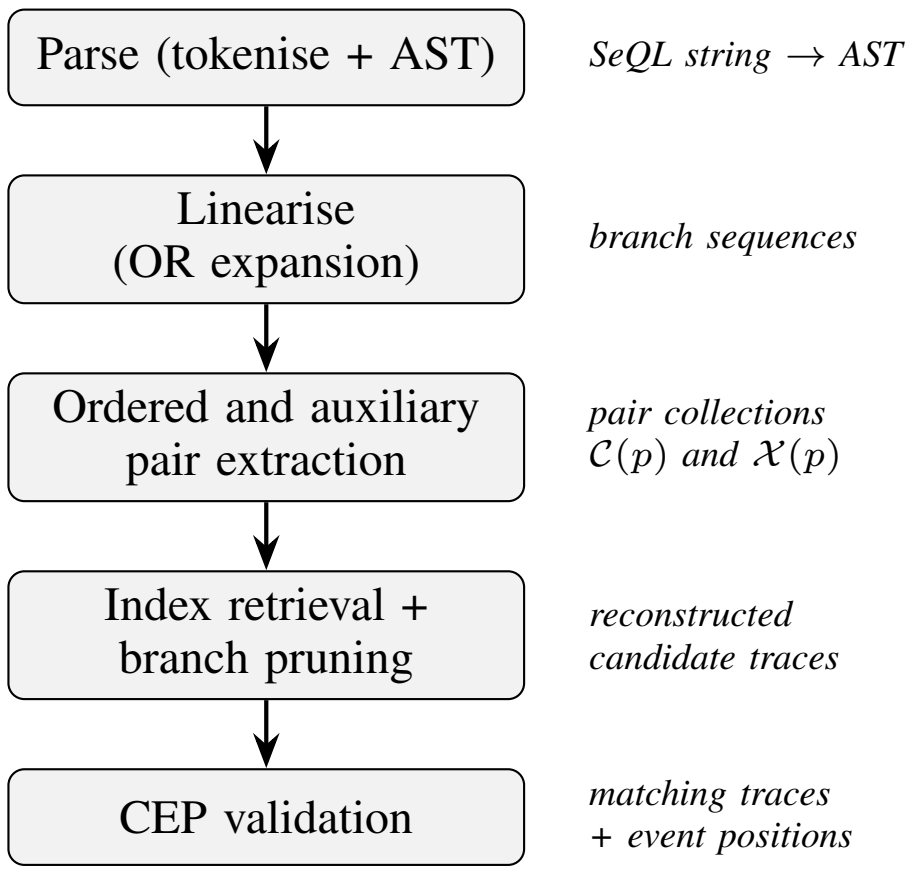
\begin{figure}[tb]
\centering
\begin{tikzpicture}[
  node distance = 0.45cm,
  box/.style = {rectangle, rounded corners=3pt, draw, fill=gray!10,
                minimum height=1.8em, minimum width=3.4cm,
                text width=3.2cm, align=center, font=\small,
                inner sep=3pt},
  lbl/.style = {font=\scriptsize\itshape, align=left},
  arr/.style = {-Stealth, thick}
]
  \node[box] (parse) {Parse (tokenise + AST)};
  \node[box, below=of parse] (lin) {Linearise\\(OR expansion)};
  \node[box, below=of lin] (pairs) {Ordered and auxiliary\\pair extraction};
  \node[box, below=of pairs] (index) {Index retrieval + branch pruning};
  \node[box, below=of index] (cep) {CEP validation};
  \draw[arr] (parse) -- (lin);
  \draw[arr] (lin) -- (pairs);
  \draw[arr] (pairs) -- (index);
  \draw[arr] (index) -- (cep);
  \node[lbl, right=0.3cm of parse] {SeQL string $\to$ AST};
  \node[lbl, right=0.3cm of lin] {branch sequences};
  \node[lbl, right=0.3cm of pairs] {pair collections\\$\mathcal{C}(p)$ and $\mathcal{X}(p)$};
  \node[lbl, right=0.3cm of index] {reconstructed\\candidate traces};
  \node[lbl, right=0.3cm of cep] {matching traces\\+ event positions};
\end{tikzpicture}
\caption{The SeQL compilation and query pipeline.}
\label{fig:pipeline}
\end{figure}

SeQL is materialised as the pattern DSL of SIESTA's query processor\footnote{\url{https://github.com/siesta-tool/siesta}}. The compiler checks variable bindings within each branch and derives the pairs in $\mathcal{C}(p)$ and $\mathcal{X}(p)$. We verified the compiled pairs of the hospital example against the implementation. SIESTA also uses the ordered pairs for statistics queries and the pattern's flat activity list for exploration queries. \Cref{fig:pipeline} summarises the processing of a detection query.

\subsection{Filter-and-Verify}
\label{sec:filter}

Through the query processor, Apache Spark~\cite{zaharia2016spark} retrieves the index entries, prunes candidate traces, and reconstructs the survivors for parallel validation.

\smallskip\noindent\textbf{1. Retrieval.}
Let $K(p)$ be the set of label pairs $(a_i.\mathit{label}, a_j.\mathit{label})$ of all pairs in $\mathcal{C}(p)$, together with the auxiliary pairs $\mathcal{X}(p)$ (\Cref{sec:aux}).  The index is scanned once with an \emph{exact pair-membership} predicate, grouped by source label:
\[
  \textstyle\bigvee_{s}\bigl(\mathit{source}=s \,\wedge\, \mathit{target} \in \{t \mid (s,t) \in K(p)\}\bigr).
\]
Unlike independent membership tests on sources and targets, this predicate admits no label combination that is absent from $K(p)$. Wildcard pairs add the disjunct $\mathit{target}=t$ for each $(\_, t)$ and the disjunct $\mathit{source}=s$ for each $(s, \_)$. 

\smallskip\noindent\textbf{2. Branch pruning.}
A retrieved trace survives if, for at least one branch, it has an
index entry for every required key defined in \Cref{sec:pairs}.
If a branch has no required keys, every retrieved trace survives.

\smallskip\noindent\textbf{3. Trace reconstruction.}
For each surviving trace, the retrieved entries are unfolded into their source and target events, de-duplicated by position, and sorted.  The result is a \emph{reduced trace}: the subsequence of events whose labels are relevant to the pattern, with their timestamps and attributes.

\smallskip\noindent\textbf{4. CEP validation.}
For each reduced trace, an adapter translates the SeQL AST and its attribute conditions into OpenCEP~\cite{opencep} and returns the matched positions. 
It splits alternations that choose between match branches and expands each starred element into an omitted variant and a \texttt{+} variant. In each variant, references to a variable use its first selected binding (\textbf{M5}). All selected occurrences of a repeated binder must share its value. Matches from all variants are merged.

For simple negations, the adapter uses OpenCEP's \textsc{Not} operator. For negated groups or patterns combining negation with Kleene closure, OpenCEP matches the positive part and the adapter checks the corresponding gaps under \textbf{M4}, including leading and trailing gaps.

For Query~4 (\Cref{sec:example}) on $\langle T_1,R_2,T_3,D_4\rangle$, these four steps retrieve $(1,4)$ through $(T,D)$, keep the trace, reconstruct all four events through $(T,R)$ and $(T,T)$, and return $(3,4)$.

\subsection{Correctness}
\label{sec:correctness}
The \emph{Filter-and-verify} procedure is correct if pruning discards no trace that matches and if the reduced trace has the same answer as the full one. We assume an unbounded lookback ($w=\infty$) and traces of at least two events, since a single-event trace has no pair entry. The proofs use the indexing policy of \Cref{sec:index-structure}.

\begin{proposition}[Pruning soundness]\label{prop:pruning}
If a branch $s\in\mathcal{L}(p)$ matches a trace $t$, then $t$ contains an index entry for every required key of $s$.
\end{proposition}

\begin{proof}[Proof sketch]
Both endpoints of a required key $(A,B)$ have quantifier $1$ or $+$.
By \textbf{M2} and \textbf{M3}, the match selects an $A$ before a $B$.
For distinct labels, the first $A$ in the trace opens an index entry
with the next $B$. If $A=B$, the trace contains at least two
occurrences of $A$, and consecutive occurrences form an identity
pair. In either case, the required key is present.
\end{proof}

\begin{proposition}[Retrieval completeness]\label{prop:retrieval}
Let $t'$ be the reduced trace of $t$. Every match of $p$ in $t'$ is a match in $t$. Conversely, if $p$ matches $t$, then $p$ matches $t'$.
\end{proposition}

\begin{proof}[Proof sketch]
For the first claim, reconstruction preserves the original positions, labels, and attributes of retrieved events. A match in $t'$ could therefore fail in $t$ only if an omitted event violated \textbf{M4}. Suppose a forbidden $X$ occurs in a gap with a selected left endpoint labelled $A$. The compiler emits $(A,X)$ for this possible left endpoint (\Cref{sec:aux}). The first $X$ after the selected $A$ is retrieved even if that $A$ lies inside a pair opened by an earlier $A$, since both have the same next $X$. For a leading gap with right endpoint $B$, the compiler emits $(X,B)$, and the first $X$ in the trace opens an entry before the selected $B$. If the forbidden label equals the endpoint label, their two occurrences are retrieved through the identity key. In every case, a violation in $t$ is visible in $t'$.

For the converse, take a match in $t$. For each annotated or
repeated position and each possible left endpoint of a forbidden
gap, the compiler emits an identity key. This retrieves every
occurrence of its label when the label occurs at least twice.
A sole occurrence is retrieved through an ordered pair with another
selected position, or through a wildcard key if it is the only
selected position.

Each remaining selected position contributes one unannotated event.
Proceeding from left to right, choose the first event of its label
after the preceding selected event, or the first in the trace if
there is no predecessor. The ordered key with the predecessor
retrieves this next occurrence. For the first position, the ordered
key with a later selected position retrieves the first occurrence,
and the wildcard keys cover a match consisting of one position.
Each replacement lies no later than the original event and preserves
the order. Moving it earlier can only shorten a forbidden gap on
its left. A position bordering a forbidden gap on its right already
retains its original event through the identity key. The resulting
selection is therefore a match whose events all occur in $t'$.
\end{proof}

Together, the propositions establish that evaluation returns exactly the matching traces. The positions returned for each trace identify a valid match in the original trace.

\subsection{Supported Fragment and Known Limitations}
\label{sec:limits}

The compiler accepts \texttt{?}, but the current adapter does not evaluate it. The adapter supports Kleene closure over single activities only and does not support negation nested inside a repeated element. It checks negated activities by label and ignores their attribute annotations. Star expansion can produce $2^r$ variants for a branch with $r$ starred elements.

Moreover, a finite lookback window $w$ bounds both the span of a match (\textbf{M6}) and the events available for validation. For example, in \texttt{!X A}, an $X$ preceding the selected $A$ may lie beyond the retrieval window. The adapter may then accept a match that the full trace would reject.

Finally, a flat branch with $u$ positive positions contributes exactly $u(u-1)/2$ ordered-pair records. Across $k$ branches of length at most $m$, this gives $O(km^2)$ records in $\mathcal{C}(p)$. Alternations at successive positions can multiply the number of branches even without nesting. Thus, the validation cost depends on how many traces survive pruning, how many events they retain, and how many variants the adapter evaluates.

\section{Preliminary Evaluation}
\label{sec:eval}

We examine whether the compiled keys preserve query answers in practice and how much validation work they save.

\paragraph{Setup.}
We use two real-life logs: the Sepsis log~\cite{mannhardt2016sepsis} of a hospital emergency department (1,050 traces, 15,214 events, 16 activities) and the BPIC~2012 loan-application log~\cite{bpic2012} (13,087 traces, 262,200 events, 24 activities).
On Sepsis, we run Queries~1--6 of \Cref{sec:example}, mapping $T$, $L$, $M$, $D$, and $R$ to \texttt{ER Sepsis Triage}, \texttt{IV Antibiotics}, \texttt{IV Liquid}, \texttt{Release A}, and \texttt{Admission IC}, and \texttt{nurse} to \texttt{org:group}.
On BPIC~2012, six queries use the same operators (\Cref{tab:eval}).
SIESTA's indexing routine with $w=\infty$ yields 57,476 and 867,470 index entries, respectively.
To isolate compilation from Spark scheduling and storage I/O, we run the compiler, steps 1--4 of \Cref{sec:filter}, and the OpenCEP adapter in a single Python~3.14 process over an in-memory copy of the index, on an AMD Ryzen~5 3600X with 24\,GB of RAM.
As the baseline, the same adapter validates every full trace, as an engine without an index must.
Times are medians of five runs and exclude index construction.

\begin{table*}[t]
\caption{BPIC~2012 queries (\texttt{res} abbreviates \texttt{org:resource}), sizes of the compiled pair sets, and matching traces per log.}
\label{tab:eval}
\centering\footnotesize
\setlength{\tabcolsep}{4pt}
\begin{tabular}{@{}llrrrr@{}}
\toprule
 & & & & \multicolumn{2}{c}{\textbf{Matching traces}} \\
\cmidrule(l){5-6}
\textbf{Q} & \textbf{Pattern on BPIC 2012} & $|\mathcal{C}(p)|$ & $|\mathcal{X}(p)|$ & \textbf{Sepsis} & \textbf{BPIC 2012} \\
\midrule
1 & \texttt{\scriptsize A\_PREACCEPTED O\_ACCEPTED} & 1 & 0 & 670 & 2,243 \\
2 & \texttt{\scriptsize A\_ACCEPTED[res=\$1] O\_CREATED[res=\$1] O\_SENT\_BACK} & 3 & 2 & 591 & 3,240 \\
3 & \texttt{\scriptsize O\_SENT (O\_SENT\_BACK || O\_CANCELLED) O\_ACCEPTED} & 6 & 0 & 591 & 2,243 \\
4 & \texttt{\scriptsize O\_SENT !O\_SENT\_BACK O\_CANCELLED} & 1 & 3 & 586 & 2,428 \\
5 & \texttt{\scriptsize O\_SENT\_BACK[res=\$1] A\_APPROVED[res!=\$1]} & 1 & 2 & 0 & 2,149 \\
6 & \texttt{\scriptsize A\_ACCEPTED[res=\$1] (!O\_CANCELLED O\_SENT[res=\$1]+ O\_ACCEPTED || A\_DECLINED)} & 4 & 4 & 670 & 3,065 \\
\bottomrule
\end{tabular}
\end{table*}

\begin{figure}[t]
\centering
\begin{minipage}[t]{0.495\textwidth}\centering
  \includegraphics[width=\linewidth]{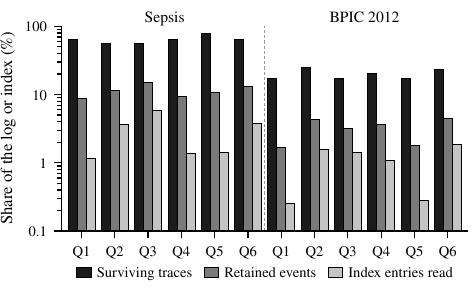}\\[-1pt]
  {\small (a) Data that reaches validation}
\end{minipage}\hfill
\begin{minipage}[t]{0.495\textwidth}\centering
  \includegraphics[width=\linewidth]{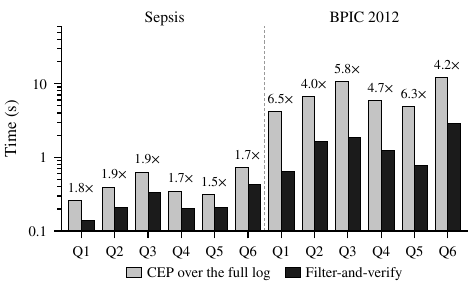}\\[-1pt]
  {\small (b) Validation time}
\end{minipage}
\caption{(a) Traces surviving pruning and events in the reduced traces, as shares of the log, and index entries read, as a share of the index. (b) Time of the baseline and of filter-and-verify, with the speed-up above each pair. Both axes are logarithmic.}
\label{fig:eval}
\end{figure}

\paragraph{Results.}
Compilation, including the adapter's variant generation, takes at most 0.35\,ms per query, and the pair counts agree with \Cref{sec:example}.
On all twelve queries, filter-and-verify returns the same traces and match positions as the baseline, in line with Propositions~\ref{prop:pruning} and~\ref{prop:retrieval}.
As \Cref{fig:eval}(a) shows, pruning keeps 17--25\% of the BPIC~2012 traces but 56--78\% of the Sepsis traces, since \texttt{Release A}, which ends most Sepsis queries, occurs in 64\% of the cases.
The reduced traces retain 4.5--23\% of the events of the surviving traces, and retrieval reads at most 1.8\% of the BPIC~2012 index and 5.8\% of the Sepsis index.
Data conditions do not prune: on Sepsis, Q5 keeps 78\% of the traces but has no match, because in all 823 cases with both activities, antibiotics are recorded by the triage group.

As \Cref{fig:eval}(b) shows, filter-and-verify is 4.0--6.5$\times$ faster than the baseline on BPIC~2012 and 1.5--1.9$\times$ faster on Sepsis, and retrieval with reconstruction accounts for less than 7\% of its time.
The cost of validating a trace, however, barely depends on its length: for Q1 on BPIC~2012, it is 0.29\,ms for a reduced trace and 0.32\,ms for a full one.
The speed-up therefore follows the share of pruned traces, and shorter traces save little at these lengths.
The exception is Kleene closure, whose cost grows with the number of repeated events, all of which a reduced trace keeps through the identity key.
A query that repeats the follow-up call \texttt{W\_Nabellen offertes}, which occurs up to 69 times in a trace, exceeded a 20\,s limit per trace on dozens of reduced traces.
End-to-end latency within SIESTA, including retrieval through Spark, is part of the full study (\Cref{sec:conclusion}).

\section{Conclusions and Future Work}
\label{sec:conclusion}
SeQL compiles patterns with alternation, quantifiers, attribute conditions, and position-scoped negation into keys for an activity-pair index. Required keys prune traces branch by branch, and auxiliary keys retrieve the events needed to validate the survivors. For traces of at least two events and an unbounded lookback, pruning and validation on the reduced traces preserve the set of matching traces. The SIESTA implementation combines index evaluation in Spark with parallel validation through OpenCEP.

A next step is to measure query throughput, pruning effectiveness, and the size of reduced traces on benchmark logs such as BPIC~\cite{vandongen2012bpic}. We also plan to investigate when forbidden-between sets can safely filter index entries before validation, and to extend the adapter to optional elements and attribute conditions on forbidden activities. Further directions include an LTL or MTL encoding for model checking \cite{pnueli1977ltl,koymans1990mtl} and an interactive workbench with query completion and visualisation of compiled pairs.

\bibliographystyle{IEEEtran}
\bibliography{references}

@inproceedings{pesic2007declare,
  author    = {Maja Pesic and Helen Schonenberg and Wil M. P. van der Aalst},
  title     = {{DECLARE}: Full Support for Loosely-Structured Processes},
  booktitle = {Proc. 11th IEEE International Enterprise Distributed Object Computing Conference (EDOC)},
  pages     = {287--298},
  publisher = {IEEE},
  year      = {2007},
  doi       = {10.1109/EDOC.2007.14}
}

@article{burattin2016mpdeclare,
  author    = {Andrea Burattin and Fabrizio Maria Maggi and Alessandro Sperduti},
  title     = {Conformance Checking Based on Multi-Perspective Declarative Process Models},
  journal   = {Expert Systems with Applications},
  volume    = {65},
  pages     = {194--211},
  year      = {2016},
  doi       = {10.1016/j.eswa.2016.08.040}
}

@article{polyvyanyy2024pql,
  author    = {Artem Polyvyanyy and Arthur H. M. ter Hofstede and Marcello La Rosa and Chun Ouyang and Anastasiia Pika},
  title     = {Process Query Language: Design, Implementation, and Evaluation},
  journal   = {Information Systems},
  volume    = {122},
  pages     = {102337},
  year      = {2024},
  doi       = {10.1016/j.is.2023.102337}
}

@inproceedings{chesani2009compliance,
  author    = {Federico Chesani and Paola Mello and Marco Montali and Fabrizio Riguzzi and Maurizio Sebastianis and Sergio Storari},
  title     = {Checking Compliance of Execution Traces to Business Rules},
  booktitle = {Business Process Management Workshops (BPM 2008)},
  series    = {LNBIP},
  volume    = {17},
  pages     = {134--145},
  publisher = {Springer},
  year      = {2009},
  doi       = {10.1007/978-3-642-00328-8_13}
}

@article{michels2018sql2016,
  author    = {Jan Michels and Keith Hare and Krishna Kulkarni and Calisto Zuzarte and Zhen Hua Liu and Beda Hammerschmidt and Fred Zemke},
  title     = {The New and Improved {SQL:2016} Standard},
  journal   = {ACM SIGMOD Record},
  volume    = {47},
  number    = {2},
  pages     = {51--60},
  year      = {2018},
  doi       = {10.1145/3299887.3299897}
}

@inproceedings{agrawal2008saseplus,
  author    = {Jagrati Agrawal and Yanlei Diao and Daniel Gyllstrom and Neil Immerman},
  title     = {Efficient Pattern Matching over Event Streams},
  booktitle = {Proc. ACM SIGMOD International Conference on Management of Data},
  pages     = {147--160},
  publisher = {ACM},
  year      = {2008},
  doi       = {10.1145/1376616.1376634}
}

@book{vanderaalst2016pm,
  author    = {Wil M. P. van der Aalst},
  title     = {Process Mining: Data Science in Action},
  edition   = {2nd},
  publisher = {Springer},
  address   = {Berlin, Heidelberg},
  year      = {2016},
  doi       = {10.1007/978-3-662-49851-4}
}

@inproceedings{schonig2016mpdeclare2,
  author    = {Stefan Sch{\"o}nig and Andreas Rogge-Solti and Cristina Cabanillas and Stefan Jablonski and Jan Mendling},
  title     = {Efficient and Customisable Declarative Process Mining with {SQL}},
  booktitle = {Proc. 28th International Conference on Advanced Information Systems Engineering (CAiSE)},
  series    = {LNCS},
  volume    = {9694},
  pages     = {290--305},
  publisher = {Springer},
  year      = {2016},
  doi       = {10.1007/978-3-319-39696-5_18}
}

@inproceedings{pnueli1977ltl,
  author    = {Amir Pnueli},
  title     = {The Temporal Logic of Programs},
  booktitle = {Proc. 18th Annual Symposium on Foundations of Computer Science (FOCS)},
  pages     = {46--57},
  publisher = {IEEE},
  year      = {1977},
  doi       = {10.1109/SFCS.1977.32}
}

@inproceedings{degiacomo2013ltlf,
  author    = {Giuseppe De Giacomo and Moshe Y. Vardi},
  title     = {Linear Temporal Logic and Linear Dynamic Logic on Finite Traces},
  booktitle = {Proc. 23rd International Joint Conference on Artificial Intelligence (IJCAI)},
  pages     = {854--860},
  publisher = {AAAI Press},
  year      = {2013}
}

@article{koymans1990mtl,
  author    = {Ron Koymans},
  title     = {Specifying Real-Time Properties with Metric Temporal Logic},
  journal   = {Real-Time Systems},
  volume    = {2},
  number    = {4},
  pages     = {255--299},
  year      = {1990},
  doi       = {10.1007/BF01995674}
}

@incollection{vogelgesang2022celonis,
  author    = {Thomas Vogelgesang and Jessica Ambrosy and David Becher and Robert Seilbeck and Jerome Geyer-Klingeberg and Martin Klenk},
  title     = {Celonis {PQL}: A Query Language for Process Mining},
  booktitle = {Process Querying Methods},
  editor    = {Artem Polyvyanyy},
  pages     = {377--408},
  publisher = {Springer},
  year      = {2022},
  doi       = {10.1007/978-3-030-92875-9_13}
}

@misc{kampik2023signal,
  author       = {Timotheus Kampik and Andre L{\"u}cke and J{\"o}rn Horstmann and Mark Wheeler and David Eickhoff},
  title        = {{SIGNAL} -- The {SAP} {Signavio} Analytics Query Language},
  howpublished = {arXiv preprint arXiv:2304.06811},
  year         = {2023},
  doi          = {10.48550/arXiv.2304.06811}
}

@misc{esper,
  author       = {{EsperTech Inc.}},
  title        = {Esper: Complex Event Processing, Streaming {SQL} and Event Series Analysis},
  howpublished = {\url{https://www.espertech.com/esper/}},
  note         = {Accessed: Dec. 10, 2026}
}

@misc{opencep,
  author       = {{OpenCEP Project}},
  title        = {{OpenCEP}: An Open-Source Complex Event Processing Library and Framework},
  howpublished = {\url{https://github.com/ilya-kolchinsky/OpenCEP}},
  note         = {Accessed: Dec. 10, 2026}
}

@article{zaharia2016spark,
  author    = {Matei Zaharia and Reynold S. Xin and Patrick Wendell and Tathagata Das and Michael Armbrust and Ankur Dave and Xiangrui Meng and Josh Rosen and Shivaram Venkataraman and Michael J. Franklin and Ali Ghodsi and Joseph Gonzalez and Scott Shenker and Ion Stoica},
  title     = {Apache {Spark}: A Unified Engine for Big Data Processing},
  journal   = {Communications of the ACM},
  volume    = {59},
  number    = {11},
  pages     = {56--65},
  year      = {2016},
  doi       = {10.1145/2934664}
}

@misc{vandongen2012bpic,
  author       = {Boudewijn F. van Dongen},
  title        = {{BPI} Challenge 2012},
  howpublished = {4TU.ResearchData, dataset},
  year         = {2012},
  doi          = {10.4121/uuid:3926db30-f712-4394-aebc-75976070e91f}
}

@article{mavroudopoulos2025sequential,
  author    = {Ioannis Mavroudopoulos and Kostas Tsichlas and Anastasios Gounaris},
  title     = {Sequential Pattern Detection: Similarities and Differences across Various Fields},
  journal   = {Data Mining and Knowledge Discovery},
  volume    = {39},
  number    = {4},
  pages     = {38},
  year      = {2025},
  doi       = {10.1007/s10618-025-01110-w}
}

@inproceedings{vanderaalst2005ltlchecker,
  author    = {Wil M. P. van der Aalst and H. T. de Beer and Boudewijn F. van Dongen},
  title     = {Process Mining and Verification of Properties: An Approach Based on Temporal Logic},
  booktitle = {On the Move to Meaningful Internet Systems 2005: CoopIS, DOA, and ODBASE},
  series    = {LNCS},
  volume    = {3760},
  pages     = {130--147},
  publisher = {Springer},
  year      = {2005},
  doi       = {10.1007/11575771_11}
}

@article{berti2023pm4py,
  author    = {Alessandro Berti and Sebastiaan van Zelst and Daniel Schuster},
  title     = {{PM4Py}: A Process Mining Library for {Python}},
  journal   = {Software Impacts},
  volume    = {17},
  pages     = {100556},
  year      = {2023},
  doi       = {10.1016/j.simpa.2023.100556}
}

@article{polyvyanyy2017querying,
  author    = {Artem Polyvyanyy and Chun Ouyang and Alistair Barros and Wil M. P. van der Aalst},
  title     = {Process Querying: Enabling Business Intelligence through Query-Based Process Analytics},
  journal   = {Decision Support Systems},
  volume    = {100},
  pages     = {41--56},
  year      = {2017},
  doi       = {10.1016/j.dss.2017.04.011}
}

@inproceedings{mavroudopoulos2021sequence,
  author    = {Ioannis Mavroudopoulos and Theodoros Toliopoulos and Anastasios Gounaris},
  title     = {Sequence Detection in Event Log Files},
  booktitle = {Proc. 24th International Conference on Extending Database Technology (EDBT)},
  pages     = {85--96},
  publisher = {OpenProceedings.org},
  year      = {2021}
}

@incollection{demurillas2022dapoq,
  author    = {Eduardo Gonz{\'a}lez L{\'o}pez de Murillas and Hajo A. Reijers and Wil M. P. van der Aalst},
  title     = {Data-Aware Process Oriented Query Language},
  booktitle = {Process Querying Methods},
  editor    = {Artem Polyvyanyy},
  pages     = {49--83},
  publisher = {Springer},
  year      = {2022},
  doi       = {10.1007/978-3-030-92875-9_3}
}

@article{esser2021graph,
  author    = {Stefan Esser and Dirk Fahland},
  title     = {Multi-Dimensional Event Data in Graph Databases},
  journal   = {Journal on Data Semantics},
  volume    = {10},
  number    = {1--2},
  pages     = {109--141},
  year      = {2021},
  doi       = {10.1007/s13740-021-00122-1}
}

@inproceedings{kuesters2025ocpq,
  author    = {Aaron K{\"u}sters and Wil M. P. van der Aalst},
  title     = {{OCPQ}: Object-Centric Process Querying and Constraints},
  booktitle = {Proc. 19th International Conference on Research Challenges in Information Science (RCIS)},
  series    = {LNBIP},
  volume    = {547},
  pages     = {383--400},
  publisher = {Springer},
  year      = {2025},
  doi       = {10.1007/978-3-031-92474-3_23}
}

@article{giatrakos2020cer,
  author    = {Nikos Giatrakos and Elias Alevizos and Alexander Artikis and Antonios Deligiannakis and Minos Garofalakis},
  title     = {Complex Event Recognition in the Big Data Era: A Survey},
  journal   = {The VLDB Journal},
  volume    = {29},
  number    = {1},
  pages     = {313--352},
  year      = {2020},
  doi       = {10.1007/s00778-019-00557-w}
}

@inproceedings{zhang2014expensive,
  author    = {Haopeng Zhang and Yanlei Diao and Neil Immerman},
  title     = {On Complexity and Optimization of Expensive Queries in Complex Event Processing},
  booktitle = {Proc. ACM SIGMOD International Conference on Management of Data},
  pages     = {217--228},
  publisher = {ACM},
  year      = {2014},
  doi       = {10.1145/2588555.2593671}
}

@article{mavroudopoulos2026comprehensive,
  title={A comprehensive scalable framework for cloud-native pattern detection with enhanced expressiveness},
  author={Mavroudopoulos, Ioannis and Balaktsis, Christos and Gounaris, Anastasios},
  journal={Information Systems},
  pages={102725},
  year={2026},
  publisher={Elsevier}
}

@inproceedings{nanopoulos2002indexing,
  author    = {Nanopoulos, Alexandros and Manolopoulos, Yannis and Zakrzewicz, Maciej and Morzy, Tadeusz},
  title     = {Indexing Web Access-Logs for Pattern Queries},
  booktitle = {Proceedings of the 4th International Workshop on Web Information and Data Management (WIDM)},
  pages     = {63--68},
  year      = {2002}
}

@inproceedings{deng2019lcjoin,
  author    = {Deng, Dong and Yang, Chengcheng and Shang, Shuo and Zhu, Fan and Liu, Li and Shao, Ling},
  title     = {{LCJoin}: Set Containment Join via List Crosscutting},
  booktitle = {2019 IEEE 35th International Conference on Data Engineering (ICDE)},
  pages     = {362--373},
  year      = {2019}
}

@misc{elasticeql,
  author       = {{Elastic}},
  title        = {{EQL} syntax reference},
  howpublished = {\url{https://www.elastic.co/guide/en/elasticsearch/reference/current/eql-syntax.html}}
}

@article{srivastava2000webusage,
  author  = {Srivastava, Jaideep and Cooley, Robert and Deshpande, Mukund and Tan, Pang-Ning},
  title   = {Web Usage Mining: Discovery and Applications of Usage Patterns from Web Data},
  journal = {ACM SIGKDD Explorations Newsletter},
  volume  = {1},
  number  = {2},
  pages   = {12--23},
  year    = {2000},
  doi     = {10.1145/846183.846188}
}

@article{navarro2018multistep,
  author  = {Navarro, Julio and Deruyver, Aline and Parrend, Pierre},
  title   = {A Systematic Survey on Multi-Step Attack Detection},
  journal = {Computers \& Security},
  volume  = {76},
  pages   = {214--249},
  year    = {2018},
  doi     = {10.1016/j.cose.2018.03.001}
}

@book{carmona2018conformance,
  author    = {Carmona, Josep and van Dongen, Boudewijn and Solti, Andreas and Weidlich, Matthias},
  title     = {Conformance Checking: Relating Processes and Models},
  publisher = {Springer},
  year      = {2018},
  doi       = {10.1007/978-3-319-99414-7}
}

@inproceedings{ramezani2014compliance,
  author    = {Ramezani Taghiabadi, Elham and Gromov, Vladimir and Fahland, Dirk and van der Aalst, Wil M. P.},
  title     = {Compliance Checking of Data-Aware and Resource-Aware Compliance Requirements},
  booktitle = {On the Move to Meaningful Internet Systems: OTM 2014 Conferences},
  series    = {Lecture Notes in Computer Science},
  publisher = {Springer},
  pages     = {237--257},
  year      = {2014},
  doi       = {10.1007/978-3-662-45563-0_14}
}

@inproceedings{nguyen2014deviance,
  author    = {Nguyen, Hoang and Dumas, Marlon and La Rosa, Marcello and Maggi, Fabrizio Maria and Suriadi, Suriadi},
  title     = {Mining Business Process Deviance: A Quest for Accuracy},
  booktitle = {On the Move to Meaningful Internet Systems: OTM 2014 Conferences},
  series    = {Lecture Notes in Computer Science},
  publisher = {Springer},
  pages     = {436--445},
  year      = {2014},
  doi       = {10.1007/978-3-662-45563-0_25}
}

@inproceedings{cho2002free,
  author    = {Junghoo Cho and Sridhar Rajagopalan},
  title     = {A Fast Regular Expression Indexing Engine},
  booktitle = {Proc. 18th International Conference on Data Engineering (ICDE)},
  pages     = {419--430},
  publisher = {IEEE},
  year      = {2002},
  doi       = {10.1109/ICDE.2002.994755}
}

@inproceedings{dindar2009dejavu,
  author    = {Nihal Dindar and Bar{\i}{\c{s}} G{\"u}{\c{c}} and Patrick Lau and Asl{\i} {\"O}zal and Merve Soner and Nesime Tatbul},
  title     = {{DejaVu}: Declarative Pattern Matching over Live and Archived Streams of Events},
  booktitle = {Proc. ACM SIGMOD International Conference on Management of Data},
  pages     = {1023--1026},
  publisher = {ACM},
  year      = {2009},
  doi       = {10.1145/1559845.1559971}
}

@misc{mannhardt2016sepsis,
author       = {F. Mannhardt},
title        = {Sepsis Cases -- Event Log},
howpublished = {4TU.ResearchData, dataset},
year         = {2016},
doi          = {10.4121/uuid:915d2bfb-7e84-49ad-a286-dc35f063a460}
}

@misc{bpic2012,
  doi = {10.4121/UUID:3926DB30-F712-4394-AEBC-75976070E91F},
  url = {https://data.4tu.nl/articles/_/12689204/1},
  author = {van Dongen, Boudewijn},
  language = {nl},
  title = {BPI Challenge 2012},
  publisher = {Eindhoven University of Technology},
  year = {2012},
  copyright = {4TU General Terms of Use}
}

\end{document}